\documentclass[
  aps,
  physrev,
  10pt,
  twocolumn,
  superscriptaddress,
  nofootinbib,
  floatfix,
  longbibliography
]{revtex4-2}

\usepackage{amsmath}
\usepackage{amssymb}
\usepackage{amsthm}
\usepackage{bm}
\usepackage{booktabs}
\usepackage{graphicx}
\usepackage{microtype}
\usepackage[colorlinks=true,allcolors=blue]{hyperref}

\newcommand{\ket}[1]{\lvert #1\rangle}
\newcommand{\bra}[1]{\langle #1\rvert}
\newcommand{\proj}[1]{\ket{#1}\!\bra{#1}}
\newcommand{\Tr}{\operatorname{Tr}}
\newcommand{\supp}{\operatorname{supp}}
\newcommand{\id}{\mathbb{I}}
\newcommand{\cH}{\mathcal{H}}
\newcommand{\cR}{\mathcal{R}}
\newcommand{\cS}{\mathcal{S}}

\newcommand{\Ftwo}{\mathbb{F}_2}
\newcommand{\PiD}{\Pi_{D,\psi}}
\newcommand{\PiPhi}{\Pi_{D,\Phi}}
\newcommand{\FPhi}{F_{D,\Phi}}
\newcommand{\nustar}{\nu^\star}

\newtheorem{theorem}{Theorem}
\newtheorem{proposition}[theorem]{Proposition}

\newtheorem{lemma}[theorem]{Lemma}
\theoremstyle{definition}

\theoremstyle{remark}

\begin{document}

\title{Logical Bell-State Verification with Limited Syndrome Information}

\author{Yunguang Han}
\email{hanyunguang@nuaa.edu.cn}
\affiliation{College of Computer Science and Technology, Nanjing University of Aeronautics and Astronautics, Nanjing 211106, People's Republic of China}

\author{Zihan Yu}
\affiliation{College of Computer Science and Technology, Nanjing University of Aeronautics and Astronautics, Nanjing 211106, People's Republic of China}

\author{Xingyuan Bu}
\affiliation{College of Computer Science and Technology, Nanjing University of Aeronautics and Astronautics, Nanjing 211106, People's Republic of China}

\author{Mohamed Nawareg}
\email{mohamed.nawareg@du.edu.eg}
\affiliation{Department of Physics, Faculty of Science, Damietta University, 34511 Damietta, Egypt}

\author{Jiabin Yuan}
\email{jbyuan@nuaa.edu.cn}
\affiliation{College of Computer Science and Technology, Nanjing University of Aeronautics and Astronautics, Nanjing 211106, People's Republic of China}

\date{\today}

\hypersetup{
  pdftitle={Logical Bell-State Verification with Limited Syndrome Information},
  pdfauthor={Yunguang Han},
  pdfsubject={Quantum state verification and quantum error correction},
  pdfkeywords={quantum state verification, quantum error correction, logical Bell states, syndrome information}
}

\begin{abstract}
We study the verification of logical Bell states specified by a Pauli
recovery when destructive measurements reveal only basis-compatible
syndrome information. If indistinguishable syndromes require opposite
Pauli corrections, perfect completeness forces a parity test to accept
both outcomes. For two identical blocks using the same decoder and local
syndrome-record rules, with separate records and all syndrome pairs
included, a positive verification gap requires a common pair of inferable
corrected parities. Within the three destructive Pauli settings, the
optimal gap is \(1/2\), or \(2/3\) when all three parities are inferable.
In the latter case, equal sampling gives a homogeneous verifier that
determines the recovered Bell fidelity and is optimal among single-copy
measurements separable across the two blocks. For the Steane code, two
maximum-likelihood decoders attain the same single-block success but
yield gaps \(0\) and \(1/2\). A decoder with two inferable parities can
correct every single-qubit error, whereas requiring
all three under the same readout restrictions forces the optimal logical
failure probability to be linear in the physical error probability.
Thus a larger verification gap can come at the expense of the code's
error suppression.
\end{abstract}

\maketitle

\section{Introduction}
\label{sec:introduction}

Logical Bell states are a basic entangled resource for error-corrected
quantum computation \cite{Bluvstein2024}. In quantum error correction
(QEC), however, the physically relevant target need not coincide with the
code space: a state outside the code space can still be mapped by a
specified recovery to the intended logical state
\cite{CalderbankShor1996,Dennis2002,Fowler2012,Terhal2015}. Code-space
membership and recovered Bell fidelity therefore characterize different
properties. This distinction is operationally relevant when logical
correlations are interpreted together with syndrome data, as in
neutral-atom experiments measuring decoded Bell parities
\cite{Bluvstein2026Architecture} and superconducting experiments
characterizing error-corrected Bell fidelity \cite{Wang2026LatticeSurgery}.
More broadly, experiments have demonstrated repeated syndrome extraction
and error detection \cite{Corcoles2015,Riste2015,Kelly2015}, active recovery
\cite{Ofek2016,RyanAnderson2021,Sivak2023}, and suppression of logical errors
with increasing code distance \cite{Acharya2023}.

Quantum state verification (QSV) certifies a specified state through
randomized pass--fail measurements, with efficiency governed by the
spectrum of the average pass operator
\cite{Pallister2018,ZhuHayashi2019MaxEnt,Yu2019Bipartite,Dangniam2020}.
For Bell and Greenberger--Horne--Zeilinger states, optimal verification
protocols identify both the relevant complete tests and their sampling
probabilities \cite{ZhuHayashi2019MaxEnt,Li2020GHZ,Han2021Networks}.
Subspace-verification methods have also been developed for stabilizer and
CSS code spaces \cite{Chen2024,Zheng2024,Hu2026CSS}; code-subspace tests can,
for example, be combined with direct fidelity estimation
\cite{FlammiaLiu2011,DaSilva2011} to certify logical magic states
\cite{Chen2024}. Logical Bell measurements constitute a related but
distinct problem. Recent work has characterized their success limits for
stabilizer codes when the available physical Bell-measurement information
is incomplete \cite{ReissVanLoock2026}. Here the objective is different:
we verify the physical preimage of a target logical Bell state defined by a
specified recovery, rather than code-subspace membership or the success of
a logical Bell measurement.

Decoder performance is usually assessed through a logical failure
probability, which different decoding strategies optimize or approximate
\cite{IyerPoulin2015,Fuentes2021,Roffe2020,DeMarti2024,Higgott2025,
Baireuther2018,Krastanov2017}, while logical benchmarking characterizes the
recovered channel \cite{Combes2017}. Syndrome data can also be used to learn
induced logical Pauli noise \cite{Wagner2023LogicalNoise}, estimate noisy
logical observables \cite{Tsubouchi2026}, or infer detector error models and
decoded logical error probabilities \cite{Takou2026}. Correlated decoding
can further exploit error propagation across logical operations
\cite{Cain2024Correlated,Zhou2025Transversal}. These approaches use syndrome
information to characterize or improve recovered logical behavior. We
instead ask whether a perfectly complete verifier can retain
state-independent rejection when the available terminal record does not
determine the Pauli-frame correction required to interpret its logical
outcome.

We consider a terminal test round after the last segment of physical noise.
The encoded blocks are measured destructively in a chosen Pauli basis,
yielding a raw logical parity together with the basis-compatible part of the
final syndrome; no complete final syndrome extraction is assumed in the base
protocol. A prespecified map \(s\mapsto C_s\) defines the logical state that
an ideal final recovery would produce, even when the full syndrome \(s\) and
the correction \(C_s\) are not obtained experimentally. The relevant
obstruction is not syndrome uncertainty by itself, but ambiguity of the
required Pauli-frame correction within an observed syndrome class. If two
unresolved syndromes require opposite corrections, both raw parity outcomes
occur for physical states that recover to the target Bell state. Perfect
completeness, imposed here on every syndrome sector, must then accept both
outcomes, so that the measurement loses its ability to reject some
orthogonal logical states.

We first characterize the strongest perfectly complete postprocessing of
the available measurements and then optimize their sampling probabilities.
For the destructive logical-Pauli settings \(X_LX_L\), \(Z_LZ_L\), and
\(-Y_LY_L\), with identical code blocks using the same decoder and local
syndrome maps and with separate local records, the verification gap is
controlled entirely by which corrected parities remain jointly inferable.
A positive gap requires a common inferable pair. The resulting optimal gap
is \(0\), \(1/2\), or \(2/3\), according to whether fewer than two, exactly
two, or all three corrected parities are commonly inferable. When all three
are inferable, equal sampling gives a homogeneous verifier and attains the
upper bound \(2/3\) for single-copy block-separable measurements
\cite{Hayashi2006LOCC,Pallister2018,ZhuHayashi2019MaxEnt}.

The Steane code makes the consequence for decoder design explicit. For its
standard destructive readout, simultaneous inferability of all three
corrected Pauli parities forces the correction functions to be affine and,
under depolarizing noise, leads to logical failure already at first order in
the physical error probability. By contrast, two inferable parities are
compatible with correcting every single-qubit error and hence with the
quadratic suppression expected from a distance-three code. We further
exhibit two maximum-likelihood decoders with the same single-block success
probability but verification gaps \(0\) and \(1/2\), respectively, for their
corresponding recovery-defined targets. Thus conventional decoder
performance alone does not determine certifiability under a restricted
syndrome record. Refining that record provides the alternative route: it
can restore corrected-parity inferability without changing the specified
recovery.

\section{Recovery-defined logical-state verification}
\label{sec:target}

Verification in the presence of a specified recovery involves two distinct
ingredients. The recovery determines which physical states represent the
desired logical output, whereas the terminal measurement determines which
tests of that target are accessible from the recorded outcomes. We first
express the recovered logical fidelity as fidelity with a
recovery-defined physical target subspace, and then characterize the
strongest perfectly complete tests available under destructive
measurements and their optimal mixtures.

\subsection{Recovery-defined target subspace}

The first step is to identify the physical target corresponding to a
desired logical state after the specified recovery. Because different
syndrome sectors can be mapped to the same logical output, this target is
generally larger than the code-space representation of that logical state.

Let \(V:\cH_L\rightarrow\cH_P\) be an isometric encoding and let
\(\Pi_0=VV^\dagger\) denote the code projector. A stabilizer code decomposes
the physical Hilbert space into mutually orthogonal syndrome subspaces
\[
  \Pi_s\Pi_{s'}=\delta_{ss'}\Pi_s,
  \qquad
  \sum_{s\in\cS}\Pi_s=\id.
\]
A fixed deterministic Pauli decoder assigns a unitary correction \(C_s\) to
each syndrome. We assume ideal Pauli recovery,
\begin{equation}
  C_s\Pi_s C_s^\dagger=\Pi_0.
  \label{eq:sector-recovery}
\end{equation}
The recovered logical channel is
\begin{equation}
  \cR_D(\rho)
  =
  \sum_s
  V^\dagger C_s\Pi_s\rho\Pi_s C_s^\dagger V.
  \label{eq:recovery}
\end{equation}
Equation~\eqref{eq:recovery} specifies the logical output of an ideal final
recovery. In a test round it may be a virtual map: the corrections \(C_s\)
need not be physically applied, and the full final syndrome \(s\) need not
be measured. The terminal verifier can use only the correction information
inferable from its recorded measurement outcome.

For the logical state \(\ket{\psi}\), write
\(
P_\psi=V\proj{\psi}V^\dagger
\)
for its encoded projector. Pulling this projector back through the recovery
gives
\begin{equation}
  \PiD
  =
  \cR_D^\ast(\proj{\psi})
  =
  \sum_s
  \Pi_s C_s^\dagger P_\psi C_s\Pi_s.
  \label{eq:target-projector}
\end{equation}

\begin{proposition}[Logical fidelity after recovery]
\label{thm:target-projector}
Under Eq.~\eqref{eq:sector-recovery}, \(\PiD\) is an orthogonal projector and
\begin{equation}
  F_{D,\psi}(\rho)
  :=
  \bra{\psi}\cR_D(\rho)\ket{\psi}
  =
  \Tr(\PiD\rho)
  \label{eq:decoder-fidelity}
\end{equation}
for every physical state \(\rho\).
\end{proposition}

The proof is given in Appendix~\ref{app:operators}. For a general noisy
recovery, the pullback is a positive effect but need not be a projector;
the subspace formulation here relies on the ideal Pauli recovery above.

The code projector and \(\PiD\) impose different acceptance conditions.
The former fixes the trivial syndrome while allowing an arbitrary logical
state. The latter includes every syndrome subspace but retains only the
logical ray mapped to \(\ket{\psi}\) by the prescribed correction. Its
support is the \emph{recovery-defined target subspace}, which permits the use of
subspace-verification methods without rejecting correctable departures from
the code space \cite{Zheng2024,Chen2024}.

A physical pass effect \(0\le\Omega\le\id\) has perfect completeness for the
recovery-defined target subspace when
\begin{equation}
  \Omega\PiD=\PiD.
  \label{eq:perfect-completeness}
\end{equation}
Write \(\PiD^\perp=\id-\PiD\). Perfect completeness implies
\(\Omega-\PiD=\PiD^\perp\Omega\PiD^\perp\ge0\), so the verification gap is
\begin{equation}
  \nu(\Omega)=1-\|\Omega-\PiD\|_\infty.
  \label{eq:gap}
\end{equation}
Here \(\|\cdot\|_\infty\) is the operator norm: the subtracted term is
the largest acceptance eigenvalue on the target's orthogonal complement.
For all \(\rho\),
\begin{equation}
  \Tr(\Omega\rho)
  \le
  1-\nu(\Omega)\,[1-F_{D,\psi}(\rho)].
  \label{eq:soundness}
\end{equation}
This is the usual subspace-verification inequality. The ordinary second-eigenvalue
gap of the lifted physical operator is generally zero because eigenvalue one
is repeated across syndrome subspaces; Eq.~\eqref{eq:gap} is the relevant
quantity.

\subsection{Destructive measurements and syndrome records}
\label{sec:strongest}
The recovery-defined target specifies what should be accepted, but a
destructive measurement generally reveals only a coarse-grained function
of the final syndrome. We therefore distinguish the full syndrome from the
record available to the verifier.

For setting \(j\), let
\begin{equation}
  \mathsf M_j=\{F_{j,z}\}_{z\in\mathcal Z_j},
  \qquad
  z=(g,\ell,h),
  \label{eq:measurement-outcome}
\end{equation}
denote the terminal measurement in a chosen physical basis. Here \(g\) is
the basis-compatible function \(g_j(s)\) of the ideal final syndrome
obtained from the destructive readout, \(\ell\) is the raw logical outcome,
and \(h=h_j(s)\) is any auxiliary information about the same final syndrome.
The base measurements below have \(h=\varnothing\) and do not perform a
complete final syndrome extraction. If auxiliary information is supplied,
we assume that it is an error-free function of the same \(s\). It may be
exported from a same-round controller record or acquired by an additional
syndrome-extraction circuit. Counts of auxiliary bits therefore describe
information requirements rather than gates, ancillas, or latency.
The measurements and syndrome functions are assumed error-free;
verification with noisy measurements requires a separate treatment
\cite{Zhang2025Noisy}.

For a fixed setting, suppress the index \(j\). Classical randomized
postprocessing accepts outcome \(z\) with probability \(q_z\), producing
\begin{equation}
  Q(\bm q)=\sum_z q_zF_z,
  \qquad 0\le q_z\le1.
  \label{eq:postprocessing}
\end{equation}
The standard stochastic postprocessing structure is reviewed in
Ref.~\cite{Leppajarvi2021}. For pure-state QSV, selecting every measurement
outcome with nonzero overlap with the desired state gives the
support-based test projector \cite{Li2020GHZ,Dangniam2020}. We lift this
construction to the recovery-defined target subspace.

\begin{proposition}[Strongest complete test for a fixed measurement]
\label{thm:strongest}
The unique minimum pass effect, in the L\"owner order, among all
postprocessings in Eq.~\eqref{eq:postprocessing} satisfying perfect
completeness is
\begin{equation}
  Q^\star
  =
  \sum_{z:\Tr(F_z\PiD)>0}F_z.
  \label{eq:strongest}
\end{equation}
Every other complete postprocessing obeys \(Q(\bm q)\ge Q^\star\).
\end{proposition}

Appendix~\ref{app:operators} proves the proposition. It also extends to a
general positive operator-valued measure
(POVM) by the same positivity argument. We retain the projector-valued
measure (PVM) formulation because destructive Pauli measurements and
their classical coarse-grainings are projective in the present model.
Evaluating these outcomes identifies the rejection events that remain
available after syndrome coarse-graining.

\subsection{Optimization over available tests}

Once the strongest perfectly complete test has been fixed for each
available measurement, the remaining freedom is how often the different
settings are sampled.

For settings \(j=1,\ldots,m\), let \(Q_j^\star\) be their strongest complete
tests. Randomly choose setting \(j\) with probability \(\mu_j\):
\begin{equation}
  \Omega(\bm\mu)
  =
  \sum_{j=1}^{m}\mu_j Q_j^\star,
  \qquad
  \bm\mu\in\Delta_m.
  \label{eq:mixture}
\end{equation}
The largest gap achievable with these measurements is
\begin{equation}
  \nustar
  =
  \max_{\bm\mu\in\Delta_m}\nu[\Omega(\bm\mu)].
  \label{eq:optimal-gap}
\end{equation}
Here \(\Delta_m\) is the probability simplex.
Proposition~\ref{thm:strongest} shows that, for the fixed measurement
settings, no alternative perfectly complete classical postprocessing can
increase this gap. The optimization problem therefore reduces to the
choice of the sampling probabilities \(\bm\mu\).

For the stabilizer measurements considered below, this optimization has a
particularly simple form. Their strongest complete pass effects are
simultaneously diagonal in a set of mutually orthogonal
syndrome--logical projectors \(\{B_b\}\) resolving the complement of the
recovery-defined target,
\[
  \sum_b B_b=\PiD^\perp.
\]
Moreover, each setting either accepts or rejects an entire such sector.
We may therefore write
\begin{equation}
  (\id-Q_j^\star)B_b=c_{jb}B_b,
  \qquad
  c_{jb}\in\{0,1\},
  \label{eq:catch}
\end{equation}
where \(c_{jb}=1\) means that setting \(j\) rejects the orthogonal sector
\(B_b\).

For the logical-stabilizer targets considered below, the sector reduction
can be established at the operator level. Let \(\{\Pi_t\}\) be the complete
syndrome PVM, \(g_j(t)\) the retained record (including any auxiliary
syndrome information), and \(S_j\) the raw, signed logical stabilizer
observable in setting \(j\). The record projectors and joint record--parity
effects are
\[
  E_{j,g}=\sum_{t:g_j(t)=g}\Pi_t,
  \qquad
  F_{j,g,\ell}=E_{j,g}\frac{\id+(-1)^\ell S_j}{2}.
\]
These effects describe the retained outcomes of the destructive readout;
they do not require full syndrome extraction. Let \(C_t\) be the prescribed
Pauli recovery, and define \(r_j(t)\) by
\(C_t^\dagger S_j C_t=(-1)^{r_j(t)}S_j\).
On the recovery-defined target in syndrome sector \(t\), the raw parity is
\(\ell=r_j(t)\). Define \(a_j(t)=1\) when \(r_j\) is constant on the record
class containing \(t\), and \(a_j(t)=0\) otherwise.
Proposition~\ref{thm:strongest} then gives the explicit pass effect
\begin{equation}
  Q_j^\star
  =
  \sum_t \Pi_t\left[
    (1-a_j(t))\id
    +a_j(t)\frac{\id+(-1)^{r_j(t)}S_j}{2}
  \right].
  \label{eq:operator-complete-test}
\end{equation}

\begin{lemma}[Sector reduction of the operator-norm gap]
\label{lem:sector-operator-gap}
Assume that the syndrome projectors commute with the raw logical
stabilizer observables and that these observables commute with one another.
Then the operators in
Eq.~\eqref{eq:operator-complete-test} commute and are jointly diagonal in
the syndrome--logical-stabilizer sectors. Let \(P_{\bm e}\) be the encoded
joint eigenprojectors of a complete logical stabilizer family defining the
target, with \(P_{\bm0}=P_\psi\), and let \(e_j\) denote the violation bit
of setting \(j\). The recovery-adjusted sectors are
\[
  B_{t,\bm e}=\Pi_t C_t^\dagger P_{\bm e}C_t\Pi_t,
  \qquad \PiD=\sum_t B_{t,\bm0}.
\]
On each nonzero sector,
\begin{equation}
  (\id-Q_j^\star)B_{t,\bm e}
  =a_j(t)e_j B_{t,\bm e},
  \qquad e_j\in\{0,1\}.
  \label{eq:sector-rejection-eigenvalue}
\end{equation}
Consequently, for \(\Omega(\bm\mu)\) in Eq.~\eqref{eq:mixture},
\begin{equation}
  \nu[\Omega(\bm\mu)]
  =
  \min_{t,\bm e\ne\bm0:\,B_{t,\bm e}\ne0}
  \sum_j\mu_j a_j(t)e_j.
  \label{eq:operator-gap-minmax}
\end{equation}
The equality holds for arbitrary physical input states, including states
with coherence between distinct syndrome sectors.
\end{lemma}

\begin{proof}
Every \(Q_j^\star\) is a function of mutually commuting syndrome projectors
and logical stabilizers. The recovery-adjusted projectors also belong to
this algebra because Pauli conjugation only changes stabilizer signs.
In particular,
\[
  S_j B_{t,\bm e}=(-1)^{r_j(t)+e_j}B_{t,\bm e}.
\]
Substitution in Eq.~\eqref{eq:operator-complete-test} proves
Eq.~\eqref{eq:sector-rejection-eigenvalue}. The orthogonal sectors resolve
\(\PiD^\perp\), so
\[
  \Omega(\bm\mu)-\PiD
  =\sum_{t,\bm e\ne\bm0}
  \left(1-\sum_j\mu_j a_j(t)e_j\right)B_{t,\bm e}.
\]
Its operator norm is the largest displayed eigenvalue, proving
Eq.~\eqref{eq:operator-gap-minmax}. Moreover, for every physical state,
\[
  \Tr[\Omega(\bm\mu)\rho]
  =\sum_t\Tr[\Omega(\bm\mu)\Pi_t\rho\Pi_t].
\]
Thus off-diagonal syndrome coherences cannot change the gap or the pass
statistics. No physical dephasing operation or block-diagonal input-state
assumption is required, and the correction functions need not be linear.
\end{proof}

For a state supported on \(B_b\), the rejection probability under the
mixture \(\Omega(\bm\mu)\) is
\(\sum_j\mu_j c_{jb}\). Hence the worst-case rejection probability, and
therefore the verification gap, is
\begin{equation}
  \nustar
  =
  \max_{\bm\mu\in\Delta_m}
  \min_b \sum_j \mu_j c_{jb}.
  \label{eq:maxmin-rejection}
\end{equation}
In particular, the gap is positive if and only if every orthogonal sector
is rejected by at least one available setting.

The same reduction applies to recovery-adjusted logical-stabilizer
measurements for arbitrary stabilizer codes whenever the coarse-grained
pass effects are diagonal in the joint syndrome--logical-stabilizer
eigenspaces and act as binary pass--fail tests on those sectors. One may
then label
\[
  b=(t,\bm e),
\]
where \(t\) is the full syndrome and \(\bm e\ne\bm0\) specifies the violated
logical stabilizers. A Pauli recovery changes each logical-stabilizer
eigenvalue by a syndrome-dependent sign, so the coefficients \(c_{jb}\)
record which syndrome--logical sectors remain distinguishable and rejected
after this correction is taken into account. For the logical Bell target,
only three orthogonal logical Bell sectors remain, and
Eq.~\eqref{eq:maxmin-rejection} admits the closed-form solution derived in
the next section.

\section{Logical Bell-state verification}
\label{sec:bell}

\subsection{Corrected Pauli parities}

\begin{figure}[b]
  \includegraphics[width=\columnwidth]{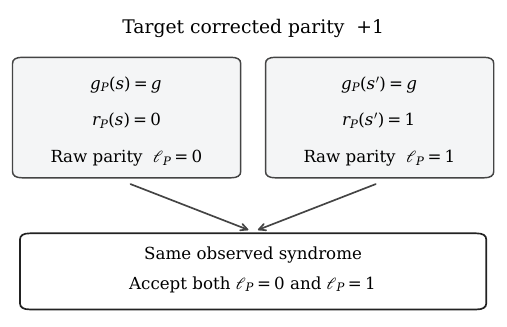}
  \caption{\label{fig:flow}
  Opposite corrections at indistinguishable syndromes. Physical states
  with syndromes \(s\) and \(s'\) both recover to the target \(+1\) logical
  parity, but have different raw parities. Since \(g_P(s)=g_P(s')\),
  perfect completeness requires the test to accept both.
  Additional information must distinguish the syndromes, or a different
  decoder must assign the same correction to them.}
\end{figure}

For a destructive logical-\(P\) test, \(P\in\{X,Y,Z\}\), let \(s\) denote
the full syndrome, \(g_P(s)\) the syndrome information visible in this
measurement, and
\(\ell_P\in\Ftwo\) the raw logical parity. The specified correction has
Pauli-frame correction bit
\begin{equation}
  r_P(s)=[C_s,P_L]\in\Ftwo.
  \label{eq:frame}
\end{equation}
Here the bracket is zero when \(C_s\) commutes with \(P_L\) and one when it
anticommutes.
The corrected parity is \(\ell_P\oplus r_P(s)\). On the \(+1\)
logical-Pauli eigenspace, the accessible outcome
\((g,\ell)\) has support exactly when
\begin{equation}
  \ell\in R_P(g),
  \qquad
  R_P(g)
  :=
  \{r_P(s):g_P(s)=g\}.
  \label{eq:frame-set}
\end{equation}

By Proposition~\ref{thm:strongest}, the strongest complete test accepts
exactly \(\ell\in R_P(g)\). A singleton \(R_P(g)\) determines the
corrected parity. If \(R_P(g)=\{0,1\}\), both outcomes must pass, so this
observed syndrome provides no rejection (Fig.~\ref{fig:flow}).

For an orthogonal logical state with violation bit \(e_P\), the raw parity is
\[
  \ell_P=r_P(s)\oplus e_P.
\]
The binary setting rejects the state precisely when \(e_P=1\) and
\(R_P[g_P(s)]\) is a singleton.

\begin{samepage}
For a multi-block parity, the relevant correction is the aggregate
\begin{equation}
  r_P^{\rm agg}(\bm s)
  =
  \bigoplus_{\beta=1}^{B}r_{P,\beta}(s_\beta).
  \label{eq:aggregate}
\end{equation}
\end{samepage}
Only the aggregate correction must be inferred; the individual block
corrections need not be reconstructed.

\subsection{Verification from logical Pauli settings}

Consider two Calderbank--Shor--Steane (CSS) code blocks, each with one logical qubit, and the state
\(\ket{\Phi^+_L}\).  Its three nontrivial logical stabilizers are
\begin{align}
  G_X&=X_LX_L,
  &
  G_Z&=Z_LZ_L,
  \nonumber\\
  G_Y&=-Y_LY_L=G_XG_Z.
  \label{eq:bell-stabilizers}
\end{align}
For the Bell tests, \(\ell_P\) is the binary outcome of the signed
stabilizer \(G_P\), before recovery. In particular, if the two uncorrected
\(Y_L\) outcomes are \(y_1,y_2\in\{\pm1\}\), then
\(\ell_Y=(1+y_1y_2)/2\). This absorbs the fixed minus sign, so each target
stabilizer has corrected parity \(\ell_P\oplus r_P^{\rm agg}(\bm s)=0\).
Label an orthogonal logical Bell state by violations
\((e_X,e_Z)\in\Ftwo^2\); then \(e_Y=e_X\oplus e_Z\).

The three \(G_P\) commute with one another and with every full syndrome
projector \(\Pi_{s_1}\otimes\Pi_{s_2}\), since logical Pauli operators
commute with the code stabilizers. Hence Lemma~\ref{lem:sector-operator-gap}
applies: the syndrome--Bell rejection probabilities below are exact
eigenvalues of the physical verifier, including for inputs with syndrome
coherences.

For a single block, define
\begin{equation}
  \begin{aligned}
  \mathcal A(s)&=\{P\in\{X,Y,Z\}:|R_P[g_P(s)]|=1\},\\
  \mathcal C&=\bigcap_s\mathcal A(s).
  \end{aligned}
  \label{eq:inferable-settings}
\end{equation}
Thus \(\mathcal A(s)\) contains the settings whose correction is inferable
at \(s\), and \(\mathcal C\) contains those inferable for every syndrome.
The three orthogonal Bell states
violate, respectively, the measurement pairs \(\{X,Y\}\),
\(\{Z,Y\}\), and \(\{X,Z\}\). A test rejects an orthogonal Bell state
exactly when its corrected parity is inferable and its stabilizer is violated.

\begin{theorem}[Pauli verification with separate syndrome records]
\label{thm:bell-classification}
Consider two identical one-logical-qubit CSS blocks using the same decoder
and the same local syndrome functions \(g_P\). In setting \(P\), retain
\((g_P(s_1),g_P(s_2))\), and require perfect completeness for every ordered
syndrome pair. With \(\mathcal C\) defined in Eq.~\eqref{eq:inferable-settings},
mixtures of the strongest complete destructive \(X,Z,Y\) tests have
\begin{equation}
 \nustar=
 \begin{cases}
 0,&|\mathcal C|\le1,\\
 1/2,&|\mathcal C|=2,\\
 2/3,&|\mathcal C|=3.
 \end{cases}
 \label{eq:product-gap}
\end{equation}
In particular, a positive gap requires a common inferable pair.
For \(|\mathcal C|=2\), equal sampling of that pair is uniquely optimal.
For \(|\mathcal C|=3\), equal sampling of all three settings is uniquely
optimal.
\end{theorem}

\begin{proof}
The XOR of two correction bits is constant on a Cartesian product of
observed syndrome classes if and only if each bit is constant on its own
class: fixing either syndrome proves necessity. The inferable settings at
\((s_1,s_2)\) are therefore \(\mathcal A(s_1)\cap\mathcal A(s_2)\).
If any such intersection has at most one setting, an orthogonal Bell
state violates only the other two settings and passes every test.
A positive gap therefore requires every intersection to contain at least
two settings. Taking \(s_1=s_2\) gives \(|\mathcal A(s)|\ge2\).
Two different two-element subsets of \(\{X,Z,Y\}\) intersect in only one
element, so they cannot both occur. All local sets must contain a common
pair.

If \(\mathcal C=\{P,Q\}\), equal sampling of \(P,Q\) rejects every
orthogonal Bell state with probability at least \(1/2\). Some local set
equals \(\{P,Q\}\); on its diagonal syndrome pair, two orthogonal Bell
states are rejected only with weights \(\mu_P\) and \(\mu_Q\).
Thus \(\nu\le\min(\mu_P,\mu_Q)\le1/2\), with equality only at
\(\mu_P=\mu_Q=1/2\). If \(|\mathcal C|=3\), the three orthogonal Bell states
have rejection probabilities \(1-\mu_X,1-\mu_Z,1-\mu_Y\). Their minimum is
maximized uniquely by \(\mu_X=\mu_Z=\mu_Y=1/3\), giving \(2/3\).
\end{proof}

The Cartesian product in this proof concerns the records and syndrome
domain, not the physical input state; no independence assumption on that
state is needed. More general syndrome records can also yield \(1/3\).
Appendix~\ref{app:general-records}
gives the general classification and its proof.

\subsection{Block-separable upper bound}

To place the three-setting strategy within a broader measurement class,
we consider pass effects that are separable across the two encoded blocks
of a single logical Bell resource. Arbitrary collective operations within
either block are allowed. On any fixed syndrome pair, the local recovery
maps reduce such an effect to a separable verifier for an ordinary
two-qubit Bell state. The corresponding separable Bell-state bound
therefore also constrains the physical verifier
\cite{Hayashi2006LOCC,Pallister2018,ZhuHayashi2019MaxEnt}.
Accordingly, the optimality statement below is restricted to
\emph{single-copy block-separable} verification; it does not claim
optimality over measurements acting collectively on several copies.

\begin{theorem}[Block-separable upper bound]
\label{thm:separable-bound}
Let \(\Omega\) be the pass effect of a single-copy, perfectly complete
verifier for the two-block recovery-defined Bell target \(\PiPhi\).
If \(\Omega\) is separable across the two physical code blocks, then
\begin{equation}
\nu(\Omega)\le\frac23.
\label{eq:separable-bound}
\end{equation}
When all three corrected parities are inferable for every syndrome
pair, the equal three-setting strategy in
Theorem~\ref{thm:bell-classification} attains this bound. Hence
\(2/3\) is the optimal verification gap within the class of
single-copy block-separable measurements, including protocols based
on local operations and classical communication (LOCC).
\end{theorem}

\begin{proof}
Fix a syndrome pair \(t=(s_1,s_2)\), let
\(\Pi_t=\Pi_{s_1}\otimes\Pi_{s_2}\), and define

$$
  W_t=(V^\dagger C_{s_1})\otimes(V^\dagger C_{s_2}).
$$

Restricted to the syndrome subspace \(\Pi_t\), this map identifies
the two physical blocks with two logical qubits. The compressed effect

$$
  \Omega_t=W_t\Pi_t\Omega\Pi_tW_t^\dagger
$$

is separable, satisfies \(0\le\Omega_t\le I\), and accepts
\(\ket{\Phi^+}\) with certainty. Every normalized logical vector
\(\ket{\varphi}\perp\ket{\Phi^+}\) maps under \(W_t^\dagger\) to a
normalized physical vector orthogonal to \(\PiPhi\), with the same
acceptance probability. Hence the maximum acceptance outside the
physical target is at least that outside the logical Bell target, and

$$
  \nu(\Omega)\le\nu(\Omega_t).
$$

For every normalized product vector \(\ket{ab}\),

$$
  |\langle\Phi^+|ab\rangle|^2\le\frac12.
$$

Applying this inequality to a separable decomposition of \(\Omega_t\)
gives

$$
  1=\bra{\Phi^+}\Omega_t\ket{\Phi^+}
  \le\frac12\Tr(\Omega_t).
$$

Perfect completeness makes \(\ket{\Phi^+}\) an eigenvector of
\(\Omega_t\) with eigenvalue one. The three eigenvalues on its
orthogonal complement therefore sum to at least one, so their maximum
is at least \(1/3\). Thus

$$
  \nu(\Omega)\le\nu(\Omega_t)\le\frac23.
$$

Attainment by the equal three-setting strategy follows from
Theorem~\ref{thm:bell-classification} under the stated inferability
condition.
\end{proof}

The syndrome-sector compression is used only to establish the bound; it
does not require full syndrome extraction in the verification protocol.
The result also concerns a single logical Bell resource rather than a
joint measurement on several independently prepared resources. Collective
multi-copy strategies constitute a different verification model and can
surpass single-copy verification benchmarks for entangled states
\cite{LiuShang2025Collective}. Such strategies are outside the measurement
class considered in Theorem~\ref{thm:separable-bound} and therefore do not
alter the \(2/3\) optimality statement within the single-copy
block-separable class.

\subsection{Fidelity inference}

The spectral gap controls a lower bound on recovered fidelity.
Whether the pass probability determines that fidelity exactly depends
on the spectrum outside the target subspace. For a physical input
state \(\rho\), write \(p_{\rm pass}=\Tr(\Omega\rho)\).

When all three corrected parities are inferable, each orthogonal Bell
state in every syndrome-pair sector violates two tests and therefore
has acceptance probability \(1/3\) under equal sampling. The verifier
is homogeneous: it has the same acceptance probability on the entire
orthogonal complement \cite{ZhuHayashi2019MaxEnt,Li2020GHZ}. Consequently,
\begin{equation}
  \Omega_3
  =
  \PiPhi+\frac13\PiPhi^\perp,
  \qquad
  \FPhi=\frac{3p_{\rm pass}-1}{2}.
  \label{eq:homogeneous-bell}
\end{equation}
Thus the three-setting pass probability determines the recovered
Bell fidelity without requiring a noise model for \(\rho\).

For an equally sampled common inferable pair, one orthogonal Bell
state violates both tests, whereas the other two violate one each.
The spectrum on the logical complement in each syndrome-pair sector
is therefore \(\{0,1/2,1/2\}\). The pass probability now gives the
tight interval
\begin{equation}
  \max\{0,2p_{\rm pass}-1\}\le \FPhi\le p_{\rm pass}.
  \label{eq:pair-fidelity}
\end{equation}
Appendix~\ref{app:fidelity-bounds} gives the general spectral bounds
and proves their tightness, including the clipped zero endpoint.
The distinction is that the common-pair verifier provides a positive
gap, but its nonuniform complement spectrum prevents the pass
probability from fixing the fidelity in general.

Entanglement witnesses based on local Pauli correlations are well
established in the stabilizer formalism
\cite{TothGuhne2005PRL,TothGuhne2005PRA}. Here the witness concerns the
logical state after the specified recovery. Every separable
two-logical-qubit state has Bell fidelity at most \(1/2\), by the
product-state overlap bound used above and convexity. Hence
Eq.~\eqref{eq:homogeneous-bell} certifies recovered logical entanglement
when \(p_{\rm pass}>2/3\), while Eq.~\eqref{eq:pair-fidelity} certifies
it when \(p_{\rm pass}>3/4\).

For \(N\) independent preparations of the same physical state \(\rho\),
with settings sampled independently from the verifier's fixed
distribution, a fidelity \(\FPhi\le1-\epsilon\) implies that all
\(N\) tests pass with probability at most
\((1-\nu\epsilon)^N\). A positive gap therefore gives the standard
finite-sample QSV certificate \cite{Li2020GHZ}. A zero-gap verifier,
by contrast, admits a state orthogonal to the target that passes with
certainty and hence provides no such state-independent certificate,
regardless of sample size.

The \(p_{\rm pass}\) in Eqs.~\eqref{eq:homogeneous-bell}
and~\eqref{eq:pair-fidelity} is the population pass probability, not
the observed pass frequency. Under the independent, identical
preparation assumption, finite data give binomial confidence bounds
on \(p_{\rm pass}\), which can then be converted into fidelity bounds.
In particular, entanglement certification requires the lower
confidence bound on \(p_{\rm pass}\) to exceed the corresponding
threshold. Verification of pure states from adversarial sources has
different statistical guarantees
\cite{ZhuHayashi2019Adversarial,ZhuHayashi2019Framework};
those guarantees are not assumed for the recovery-defined target
subspace considered here.

When the corrected parities of a desired pair are not inferable for
a fixed decoder, additional syndrome information can distinguish
syndromes requiring opposite corrections without changing the
recovery-defined target. Appendix~\ref{app:refinement} states the finite
selection problem used for this purpose in the Steane analysis below.

\section{Steane-code decoding under verification constraints}
\label{sec:steane}

The preceding analysis treats the recovery as fixed and determines which
corrected logical parities remain inferable from the available syndrome
records. We now reverse that perspective and regard inferability as a
constraint on decoder design. The Steane code provides a concrete setting
in which the verification constraints become algebraic restrictions on the
decoder and can be compared directly with conventional decoding
performance.

We use the Steane code to address two questions. Can decoders with the same
decoding success yield different verification gaps? And what recovery
performance is compatible with requiring two, or all three, corrected
Pauli parities to be inferable? We answer the three-parity question
analytically and use finite enumeration for the two-parity constraint,
assessing both single-block decoding success and recovered Bell fidelity.

\subsection{Code, noise, and decoder performance}

We use the \([[7,1,3]]\) Steane code \cite{Steane1996,Gottesman1997}, with
three matched \(X\)- and \(Z\)-type Hamming checks and logical
\(
X_L=X^{\otimes7}, Z_L=Z^{\otimes7}
\).
Write its full syndrome as \(s=(u,v)\), where \(u\) and \(v\) are the
\(X\)- and \(Z\)-type components. Destructive \(X\), \(Z\), and \(Y\)
measurements expose
\begin{equation}
  g_X=u,\qquad
  g_Z=v,\qquad
  g_Y=u\oplus v.
  \label{eq:visible-records}
\end{equation}
The \(Y\) relation follows from the matched CSS generators
\(S_{X,a}S_{Z,a}=S_{Y,a}\), which are diagonal in the physical \(Y\)
basis. For two blocks, the observed syndrome values are concatenated and
the correction bits are combined as in Eq.~\eqref{eq:aggregate}.

A fixed decoder is selected at design time from the single-qubit Pauli
channel
\begin{equation}
  \begin{aligned}
  \mathcal E(\rho)
  &=
  p_I\rho+p_X X\rho X+p_Y Y\rho Y\\
  &\quad +p_Z Z\rho Z,
  \qquad
  p_I=1-p_X-p_Y-p_Z.
  \end{aligned}
  \label{eq:pauli-channel}
\end{equation}
The seven physical qubits are affected independently and identically by
\(\mathcal E^{\otimes7}\). This model ranks possible recoveries; every
reported QSV gap remains a state-independent worst-case statement over
arbitrary physical states.

For a physical Pauli error \(E\) with syndrome \(S(E)\), correction by
\(C_{S(E)}\) leaves a
residual logical Pauli. Its distribution is
\begin{equation}
  q_f(D)
  =
  \Pr\!\left[
    \operatorname{frame}(C_{S(E)}E)=f
  \right],
  \qquad
  f\in\{I,X,Z,Y\}.
  \label{eq:residual-logical-channel}
\end{equation}
The single-block decoding success is
\begin{equation}
  F_{\rm dec}(D)=q_I(D).
  \label{eq:decoder-success}
\end{equation}
For this Pauli channel, it is also the logical entanglement fidelity.
Maximizing it without a verification constraint gives maximum-likelihood
decoding over logical classes \cite{IyerPoulin2015,Fuentes2021,Chubb2021}.

For two independently and identically affected blocks using the same
decoder, the recovered Bell fidelity is
\begin{equation}
  F_{\Phi}^{\rm rec}(D)=\sum_f q_f(D)^2.
  \label{eq:recovered-bell-fidelity}
\end{equation}
Indeed, the two residual logical Paulis leave \(\ket{\Phi^+}\) unchanged if
and only if their classes agree. These two recovery metrics depend on the
noise model, whereas \(\nustar\) is the state-independent verification
guarantee once the recovery is fixed. Appendix~\ref{app:probability-conventions}
gives the joint syndrome--logical-class probabilities used to compute
\(q_f\), including the reference corrections and tie conventions.

\subsection{Verification constraints on Pauli corrections}

For the Steane readout, the Bell-state verification conditions of
Sec.~\ref{sec:bell} translate directly into constraints on the decoder's
Pauli-frame corrections. A two-setting protocol requires the same pair of
corrected Pauli parities to be inferable for every syndrome value, whereas
the three-setting protocol requires all three. By
Theorem~\ref{thm:bell-classification},
\(\nustar\ge 1/2\) exactly when the available syndrome information
determines one common pair among \(XZ\), \(XY\), and \(ZY\), and
\(\nustar=2/3\) exactly when all three corrected parities are inferable.

We quantify the corresponding restriction on conventional decoding by
\begin{equation}
  F_{\rm dec}^\star(\nu_0)
  =
  \max_D F_{\rm dec}(D)
  \quad\text{subject to}\quad
  \nustar(D)\ge\nu_0,
  \label{eq:codesign}
\end{equation}
for \(\nu_0\in\{1/2,2/3\}\).
For the recovered Bell resource, the analogous target-specific quantity is
\begin{equation}
  F_{\Phi}^{\star}(\nu_0)
  =
  \max_D F_{\Phi}^{\rm rec}(D)
  \quad\text{subject to}\quad
  \nustar(D)\ge\nu_0.
  \label{eq:bell-codesign}
\end{equation}
We evaluate both objectives over the same decoder family.
Equation~\eqref{eq:codesign} measures the cost of the verification
constraint relative to conventional single-block decoding, whereas
Eq.~\eqref{eq:bell-codesign} measures the quality of the recovered Bell
resource directly.

Under the separate-record, full-product setting considered here,
inferability of the aggregate two-block correction is equivalent to
inferability of the corresponding blockwise correction. To see the
nontrivial direction, fix the syndrome of the second block. Any two
blockwise syndromes that give the same visible record but require opposite
correction bits then remain indistinguishable at the two-block level.
Thus each required blockwise correction bit must be a Boolean function of
the corresponding three-bit visible syndrome.

For the \(\nu_0=1/2\) constraint, we evaluate
Eqs.~\eqref{eq:codesign} and~\eqref{eq:bell-codesign} by exhausting the
three possible setting pairs and the \(2^8\times2^8\) Boolean correction
functions associated with each pair.
Equation~\eqref{eq:product-gap} ensures that this search covers every
decoder with a positive gap in the basic two-setting protocol.

Requiring all three corrected parities to be inferable is qualitatively
more restrictive. In the Steane readout, the three visible records
\(u\), \(v\), and \(u\oplus v\), together with
\(r_Y=r_X\oplus r_Z\), impose a consistency relation among the three
correction functions. This relation can be solved analytically and leads
to the structural restriction derived next.

\subsection{Parity inferability and error suppression}

The three visible syndrome records are not independent:
\(g_X=u\), \(g_Z=v\), and \(g_Y=u\oplus v\).
If all three corrected parities are inferable, their correction functions
must also satisfy \(r_Y=r_X\oplus r_Z\). These two requirements impose an
additive consistency condition over \(\Ftwo^m\), which forces the
correction functions to be affine.

\begin{proposition}[Three inferable Pauli corrections]
\label{thm:affine-frames}
Suppose the full syndrome ranges over
\((u,v)\in\Ftwo^m\times\Ftwo^m\), the available records are
\(g_X=u\), \(g_Z=v\), and \(g_Y=u\oplus v\), and the correction bits obey
\(r_Y=r_X\oplus r_Z\). All three corrections are inferable if and only if
there exist \(a\in\Ftwo^m\) and \(c_X,c_Z\in\Ftwo\) such that
\begin{align}
 r_X(u,v)&=a\cdot u\oplus c_X,\nonumber\\
 r_Z(u,v)&=a\cdot v\oplus c_Z,\nonumber\\
 r_Y(u,v)&=a\cdot(u\oplus v)\oplus c_X\oplus c_Z.
 \label{eq:affine-frames}
\end{align}
There are \(2^{m+2}\) such triples of correction functions.
\end{proposition}

\begin{proof}
Inferability gives functions satisfying
\[
  f_X(u)\oplus f_Z(v)=f_Y(u\oplus v).
\]
Set \(c_X=f_X(0)\), \(c_Z=f_Z(0)\), and
\[
  h(w)=f_Y(w)\oplus c_X\oplus c_Z.
\]
Taking \(v=0\) or \(u=0\) gives
\[
  f_X(u)=h(u)\oplus c_X,
  \qquad
  f_Z(v)=h(v)\oplus c_Z,
\]
and hence
\[
  h(u\oplus v)=h(u)\oplus h(v).
\]
Every additive map on \(\Ftwo^m\) is linear, so
\(h(w)=a\cdot w\) for some \(a\in\Ftwo^m\).
Conversely, Eq.~\eqref{eq:affine-frames} satisfies all three
inferability conditions.
\end{proof}

The full product domain and the three specified records are essential to
Proposition~\ref{thm:affine-frames}. For the Steane code, \(m=3\), so the
proposition leaves only \(2^{5}=32\) logical correction rules, with
physical representatives identified up to stabilizers. The residual error
for each rule is a Pauli parity on a fixed support, allowing the constrained
decoding performance to be evaluated analytically.

Define the single-qubit Pauli-channel eigenvalues
\[
 \begin{aligned}
 \lambda_X&=1-2(p_Y+p_Z),\\
 \lambda_Z&=1-2(p_X+p_Y),\\
 \lambda_Y&=1-2(p_X+p_Z).
 \end{aligned}
\]
When all \(\lambda_P\ge0\), the optimal three-parity scores are
\begin{align}
 F_{\rm dec}^\star(2/3)
 &=\frac{1+\lambda_X^3+\lambda_Y^3+\lambda_Z^3}{4},\nonumber\\
 F_{\Phi}^{\star}(2/3)
 &=\frac{1+\lambda_X^6+\lambda_Y^6+\lambda_Z^6}{4}.
 \label{eq:three-parity-scores}
\end{align}
Equation~\eqref{eq:affine-frames} makes the residual logical error a Pauli
parity on the support of
\(\mathbf1\oplus H_{\rm Ham}^{\mathsf T}a\), up to a fixed relabeling.
These supports have weight three or seven, and weight three maximizes both
scores when the channel eigenvalues are nonnegative.
Appendix~\ref{app:ml} gives the derivation.
The formulas cover the full noise grid used below, so no numerical decoder
optimization is required for the three-parity constraint.

The structural restriction has a direct low-noise consequence.
For total error probability
\(p=p_X+p_Y+p_Z\) tending to zero at fixed bias,
Eq.~\eqref{eq:three-parity-scores} gives
\begin{align}
 1-F_{\rm dec}^\star(2/3)&=3p+O(p^2),\nonumber\\
 1-F_{\Phi}^\star(2/3)&=6p+O(p^2).
 \label{eq:linear-failure}
\end{align}
Thus enforcing all three inferable corrected parities produces
first-order logical failure.

By contrast, two inferable parities are compatible with correction of
every single-qubit Pauli error. Consider independent Hamming decoding of
the \(X\)- and \(Z\)-error components, with no correction at zero syndrome
and the unique single-qubit correction otherwise. Since every nontrivial
correction has odd weight, the corresponding correction functions are
\[
  r_X(u,v)=\mathbf1_{u\ne0},
  \qquad
  r_Z(u,v)=\mathbf1_{v\ne0}.
\]
They are inferable from \(u\) and \(v\), respectively, so this decoder
supports the gap-\(1/2\) protocol and corrects every single-qubit Pauli
error, including \(Y\).

Let
\[
  B(p)=1-(1-p)^7-7p(1-p)^6
\]
be the probability that at least two physical qubits are faulty. Then
\begin{align}
 1-F_{\rm dec}^\star(1/2)
 &\le B(p)=21p^2+O(p^3),\nonumber\\
 1-F_\Phi^\star(1/2)
 &\le 2B(p)=42p^2+O(p^3).
 \label{eq:two-parity-quadratic}
\end{align}
The second inequality follows from
\(F_\Phi^{\rm rec}\ge q_I^2\).

Hence the verification constraint separates two regimes under the same
terminal syndrome records:
two inferable parities are compatible with quadratic error suppression,
whereas requiring all three forces a linear contribution.
This restriction concerns verification-compatible decoding, not the
Steane code's error-correction capability when unrestricted syndrome
information is available.

\subsection{Decoder comparison}

We first consider the representative \(Y\)-biased Pauli channel
\begin{equation}
  (p_X,p_Y,p_Z)=(0.005,0.05,0.005).
  \label{eq:representative}
\end{equation}
Table~\ref{tab:steane} compares three decoder choices at this channel.
Because the recovery map is decoder dependent, changing the decoder
generally changes the corresponding recovery-defined target subspace.
The comparison therefore does not concern different verification
strategies for a fixed physical target. Rather, it shows how decoders with
similar conventional recovery performance can induce targets with very
different certifiability under the same restricted syndrome record.

\begin{table}[ht]
\caption{\label{tab:steane}
Representative decoders at Eq.~\eqref{eq:representative}. The second
decoder is also maximum likelihood. At this channel, the second and third
rows maximize both \(F_{\rm dec}\) and \(F_{\Phi}^{\rm rec}\) under their
respective verification constraints.}
\footnotesize
\setlength{\tabcolsep}{3pt}
\begin{ruledtabular}
\begin{tabular}{lcccc}
Decoder
& \shortstack{Inferable\\parities}
& \(F_{\rm dec}\)
& \(F_{\Phi}^{\rm rec}\)
& \(\nustar\)\\
\hline
Reference
& \(Y\) & \(0.94961559\) & \(0.90411246\) & \(0\)\\
Two-parity
& \(X,Y\) & \(0.94961559\) & \(0.90411269\) & \(1/2\)\\
Three-parity
& \(X,Z,Y\) & \(0.83778250\) & \(0.71995124\) & \(2/3\)\\
\end{tabular}
\end{ruledtabular}
\end{table}

A reference maximum-likelihood decoder uses the logical-class order
\(I<X<Z<Y\) to resolve exact ties, with the reference corrections and
integer probability convention specified in Appendix~\ref{app:ml}.
The available syndrome information determines
its \(Y\) correction but not its \(X\) and \(Z\) corrections, and
Theorem~\ref{thm:bell-classification} therefore gives \(\nustar=0\).
The exhaustive search finds a second maximum-likelihood decoder for which
the \(X\) and \(Y\) corrected parities are inferable. Their equal mixture has
\(\nustar=1/2\).

The two decoders have exactly the same single-block success,
\(F_{\rm dec}=0.9496155881\), while their recovered Bell fidelities differ
by only \(2.34\times10^{-7}\). Their residual logical-Pauli distributions
have total-variation distance \(2.42\times10^{-4}\). The large change in
verification gap is therefore accompanied by only small changes in both
reported recovery metrics and in the residual Pauli distribution. Requiring
all three corrected Pauli tests gives the homogeneous value \(2/3\), but
the best such decoder has the substantially lower recovery performance
reported in Table~\ref{tab:steane}.

\begin{figure*}[t]
  \includegraphics[width=\textwidth]{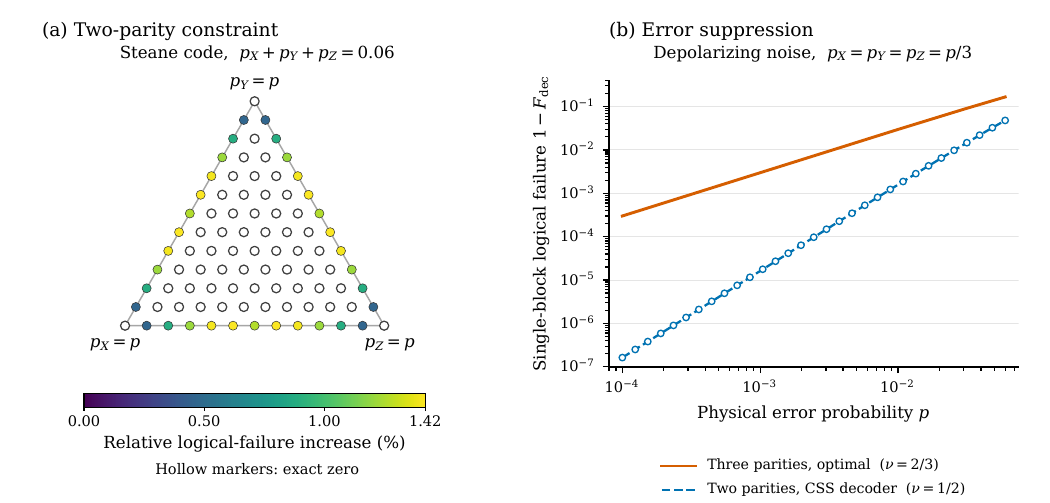}
  \caption{\label{fig:steane-results}
  Recovery performance with limited syndrome information.
  (a) Relative increase \(\eta_{1/2}\) in single-block failure probability
  when two corrected parities must be inferable. The 91 channels have
  \(p_X+p_Y+p_Z=0.06\); vertices denote pure \(X,Y,Z\) noise at this rate.
  Hollow markers denote exact zero, and no interpolation is used.
  (b) Single-block logical failure \(1-F_{\rm dec}\) under depolarizing noise,
  \(p_X=p_Y=p_Z=p/3\). The three-parity optimum follows
  Eq.~\eqref{eq:three-parity-scores}. Markers give the enumerated
  independent \(X/Z\) Hamming decoder, a feasible two-parity strategy;
  the connecting line uses its exact weight-enumerator polynomial.
  The two curves have leading behavior \(3p\) and \(49p^2/3\),
  respectively.}
\end{figure*}

To test whether the two-test result is confined to a symmetric noise model,
we optimize the decoder over the barycentric grid
\begin{equation}
  \begin{aligned}
  (p_X,p_Y,p_Z)
  &=
  0.06\frac{(n_X,n_Y,n_Z)}{12},\\
  n_X+n_Y+n_Z&=12,
  \end{aligned}
  \label{eq:pauli-simplex-grid}
\end{equation}
and report the relative logical-failure overhead
\begin{equation}
  \eta_{1/2}
  =
  \frac{
    F_{\rm dec}^{\rm max}-F_{\rm dec}^{\star}(1/2)
  }{
    1-F_{\rm dec}^{\rm max}
  }.
  \label{eq:relative-overhead}
\end{equation}
Figure~\ref{fig:steane-results}(a) shows this quantity.
Here \(F_{\rm dec}^{\rm max}\) is the unconstrained optimum and
\(F_{\rm dec}^{\star}(1/2)\) is the best success among decoders for which
two corrected Pauli parities are inferable. Across the sampled simplex,
\(\eta_{1/2}\le0.0142\); many sampled noise models have zero overhead.
Thus the small penalty is not limited to points at which a
verification-compatible decoder is itself maximum likelihood. By contrast,
requiring all three corrected tests reduces
\(F_{\rm dec}\) by \(0.10\)--\(0.13\) on the same grid.

At all 91 grid points and for both constraints, the two objective maxima
are jointly attained, as verified by exact integer scores.
Strengthening the requirement from two inferable parities to all three
decreases the optimal recovered Bell fidelity by \(0.16\)--\(0.23\).
These are finite-grid results, with no assertion between sampled points;
the complete scores are included in the reproducibility package.

\begin{samepage}
Figure~\ref{fig:steane-results}(b) compares the analytic three-parity
optimum with the enumerated independent \(X/Z\) Hamming decoder under
depolarizing noise. The curves exhibit the linear and quadratic orders
established above.
\end{samepage}

\subsection{Refining the syndrome record}

Changing the decoder is not the only way to make a corrected Pauli parity
inferable. A complementary option is to keep the decoder, and hence its
recovery-defined target, fixed while refining the terminal syndrome record
with additional information. We restrict these refinements to the raw
syndrome coordinates specified in Appendix~\ref{app:refinement} and search
over their subsets.

For the reference decoder at Eq.~\eqref{eq:representative}, six
basis-specific auxiliary syndrome bits are necessary and sufficient to make
two corrected Pauli parities inferable, while twelve are required for all
three. For the two-parity decoder, the \(X\) and \(Y\) corrections are
already inferable, so no additional bits are needed for the two-setting
protocol and six are sufficient to make the remaining parity inferable.
Bits used in different measurement bases are counted separately; if
\(m_P\) bits are supplied in basis \(P\), the total basis-specific count is
\(\sum_P m_P\), whereas the average number supplied per test is
\(\sum_P\mu_P m_P\).

These minima refer only to refinements by the allowed raw syndrome
coordinates and should not be interpreted as universal information costs.
If a controller already has access to the full final syndrome and the
corresponding correction, it can instead provide the required correction
bit directly. Acquiring that information when it is not already available
requires additional physical measurement and is implementation dependent.
Likewise, syndrome information from an earlier QEC cycle represents the
final syndrome only in the absence of intervening errors.

\newpage
\section{Discussion}
\label{sec:discussion}

Logical-state verification after recovery depends on both the recovery
rule and the information available to interpret the measurements.
The recovery defines the physical target, whereas the recorded syndrome
determines which corrected parities can be tested. Decoding accuracy
alone therefore does not determine verification capability. Changing the
decoder generally changes the target subspace; providing more syndrome
information leaves it unchanged. These choices can remove the same parity
ambiguity, but they do not certify the same physical property in general.

The Steane example shows why a larger verification gap need not be a
better choice for an error-corrected resource. Under the specified
destructive readout, two parity tests can preserve single-error
correction, while requiring all three forces first-order logical failure.
The statistical advantage of the three-test verifier is then accompanied
by weaker error suppression. This restriction comes from requiring the
corrections to be inferable, not from the code itself. Additional syndrome
information can relax it without changing the recovery. The verification
gap should consequently be assessed together with recovered-state
quality and the information needed to perform the tests.

Our results isolate this tradeoff for ideal Pauli recovery, trusted
single-copy measurements, and perfectly complete tests. The verification
guarantee does not rely on a noise model: even a rare unresolved syndrome
can obstruct a universal certificate. Such an obstruction does not rule
out inference based on additional noise assumptions. The test criterion
extends to the commuting logical-stabilizer measurements described above,
whereas the error-suppression separation is established here for the
Steane code. Extending it to noisy syndrome records or larger codes
remains open. The design question is to retain enough correction
information for certification while preserving the error suppression
that the encoding is intended to provide.

\begin{acknowledgments}
 The authors acknowledge support from the National Natural Science Foundation of China (Grants No. 62671305 and No. 62201252) and the Fundamental Research Funds for the Central Universities (Grants No. NS2025030 and No. NL2026011).
\end{acknowledgments}

\section*{Data availability}

The code and data supporting the results of this study are available in the
\href{https://github.com/brant-fudan/logical-bell-verification}{GitHub repository}.

\appendix

\section{Proofs for recovery-defined verification}
\label{app:operators}

This appendix collects the operator-level results used in
Sec.~\ref{sec:target}. We first establish the recovery-defined target
projector, then prove the optimality of the strongest perfectly complete
classical postprocessing, and finally derive the spectral-gap and fidelity
bounds.

\subsection{Recovery-defined target projector}

Let
\[
  T_s=\Pi_s C_s^\dagger P_\psi C_s\Pi_s.
\]
Equation~\eqref{eq:sector-recovery} implies
\[
  \Pi_s C_s^\dagger P_\psi C_s\Pi_s
  =
  C_s^\dagger P_\psi C_s\Pi_s,
\]
because \(C_s^\dagger P_\psi C_s\) is supported inside the syndrome
subspace \(\Pi_s\). Consequently,
\begin{align}
  T_s^2
  &=
  \Pi_s C_s^\dagger P_\psi C_s\Pi_s
  C_s^\dagger P_\psi C_s\Pi_s
  \nonumber\\
  &=
  \Pi_s C_s^\dagger P_\psi^2 C_s\Pi_s
  =
  T_s.
\end{align}
Orthogonality of the syndrome projectors gives
\(T_sT_{s'}=0\) for \(s\ne s'\). Hence
\[
  \PiD=\sum_s T_s
\]
is an orthogonal projector.

Moreover,
\begin{align}
  \bra{\psi}\cR_D(\rho)\ket{\psi}
  &=
  \sum_s
  \Tr\!\left(
    P_\psi C_s\Pi_s\rho\Pi_s C_s^\dagger
  \right)
  \nonumber\\
  &=
  \Tr(\PiD\rho),
\end{align}
which proves Proposition~\ref{thm:target-projector}.

\subsection{Strongest complete postprocessing}

For Proposition~\ref{thm:strongest}, write a classical pass effect as
\[
  Q=\sum_z q_z F_z,
  \qquad
  0\le q_z\le1.
\]
Positivity and perfect completeness give
\[
  0
  =
  \Tr[(\id-Q)\PiD]
  =
  \sum_z
  (1-q_z)\Tr(F_z\PiD).
\]
Every term in the final sum is nonnegative. Therefore
\[
  q_z=1
  \qquad
  \text{whenever}
  \qquad
  \Tr(F_z\PiD)>0.
\]
For the remaining outcomes,
\(\Tr(F_z\PiD)=0\). Since \(F_z\ge0\), this implies that \(F_z\)
annihilates the recovery-defined target subspace. Assigning coefficient
zero to all such outcomes therefore preserves perfect completeness and
gives the pass effect in Eq.~\eqref{eq:strongest}.

Any other perfectly complete classical postprocessing can only assign
larger coefficients to these target-orthogonal outcomes and hence produces
a pass effect no smaller in the L\"owner order. Thus
Eq.~\eqref{eq:strongest} is the strongest rejection test compatible with
perfect completeness.

\subsection{Verification gap and fidelity bounds}
\label{app:fidelity-bounds}

Perfect completeness also block diagonalizes an arbitrary Hermitian pass
effect. From
\[
  \Omega\PiD=\PiD
\]
and Hermiticity,
\(\PiD\Omega=\PiD\), so
\[
  \Omega
  =
  \PiD
  +
  \PiD^\perp\Omega\PiD^\perp.
\]
Thus \(\Omega-\PiD\) is positive semidefinite, vanishes on the target
subspace, and has operator norm equal to the largest acceptance
eigenvalue on the orthogonal complement. This establishes
Eq.~\eqref{eq:gap}. Equation~\eqref{eq:soundness} follows immediately
from
\[
  \PiD^\perp\Omega\PiD^\perp
  \le
  (1-\nu)\PiD^\perp.
\]

For a nontrivial target complement, define
\begin{align}
  \tau(\Omega)
  &=
  \lambda_{\min}\!\left[
    \Omega\big|_{\supp(\PiD^\perp)}
  \right],
  \nonumber\\
  \beta(\Omega)
  &=
  1-\nu(\Omega).
  \label{eq:tau-beta}
\end{align}
Thus \(\tau\) and \(\beta\) are respectively the smallest and largest
acceptance eigenvalues on the orthogonal complement.

For
\[
  p_{\rm pass}=\Tr(\Omega\rho),
  \qquad
  F_{D,\psi}=\Tr(\PiD\rho),
\]
the block form above gives
\[
  F_{D,\psi}
  +
  \tau(1-F_{D,\psi})
  \le
  p_{\rm pass}
  \le
  F_{D,\psi}
  +
  \beta(1-F_{D,\psi}).
\]
For a positive-gap verifier, \(\beta<1\), and solving these inequalities
for \(F_{D,\psi}\) yields
\begin{equation}
  \max\!\left\{
    0,
    \frac{p_{\rm pass}-\beta}{1-\beta}
  \right\}
  \le
  F_{D,\psi}
  \le
  \min\!\left\{
    1,
    \frac{p_{\rm pass}-\tau}{1-\tau}
  \right\}.
  \label{eq:fidelity-interval}
\end{equation}

Both bounds are tight on the achievable range of \(p_{\rm pass}\).
For \(p_{\rm pass}\ge\beta\), the lower endpoint is attained by mixing a
target state with a complement eigenstate of eigenvalue \(\beta\).
For
\[
  \tau\le p_{\rm pass}\le\beta,
\]
a mixture of complement eigenstates with eigenvalues \(\tau\) and
\(\beta\) attains the lower endpoint zero. The upper endpoint is attained
by mixing a target state with a complement eigenstate of eigenvalue
\(\tau\).

In particular, for the two-setting Bell protocol, the zero lower bound
for \(p_{\rm pass}\le1/2\) is attained by mixing complement eigenstates
with eigenvalues \(0\) and \(1/2\). If
\[
  \tau=\beta<1,
\]
the verifier is homogeneous and both bounds reduce to
\[
  F_{D,\psi}
  =
  \frac{p_{\rm pass}-\beta}{1-\beta}.
\]

\section{General syndrome-record classification}
\label{app:general-records}

The Bell-state classification in
Theorem~\ref{thm:bell-classification} assumes separate syndrome records
constructed from identical local rules on the two code blocks. Here we
relax that restriction and allow an arbitrary record \(g_P(t)\) for each
measurement setting \(P\). This more general model also explains why a
gap of \(1/3\), absent under the separate identical-record assumptions of
the main text, can occur for general syndrome records.

Let
\[
  t=(s_1,s_2)
\]
denote the full syndrome pair, and let \(g_P(t)\) be the record available
in setting \(P\in\{X,Z,Y\}\). The corresponding observed class is
\[
  [t]_P
  =
  \{t':g_P(t')=g_P(t)\},
\]
which contains all full syndrome pairs indistinguishable from \(t\) in
that setting.

Here each retained record is an error-free classical function of the same
full syndrome, as in Sec.~\ref{sec:strongest}, with joint record--parity
effects as specified before Lemma~\ref{lem:sector-operator-gap}.
The record projectors therefore remain sums of the commuting \(\Pi_t\),
even for joint or nonlinear record functions. The lemma consequently
justifies the operator-norm sector reduction also in this general model;
it does not require separate local records or syndrome-dephased inputs.

Define the corrected parities that remain inferable at \(t\) by
\begin{equation}
  \mathcal A_t
  =
  \left\{
    P\in\{X,Z,Y\}:
    r_P^{\rm agg}(t')
    =
    r_P^{\rm agg}(t)
    \quad
    \forall t'\in[t]_P
  \right\}.
  \label{eq:pure-setting-set}
\end{equation}
Thus \(P\in\mathcal A_t\) exactly when the aggregate Pauli-frame
correction required in setting \(P\) is constant over the observed class
of \(t\). The strongest perfectly complete test in setting \(P\) rejects
a sector \((t,e_X,e_Z)\) exactly when
\[
  P\in\mathcal A_t
  \qquad\text{and}\qquad
  e_P=1.
\]

For a finite set of full syndrome pairs, consider mixtures of the
strongest perfectly complete tests associated with the destructive
logical \(X\), \(Z\), and \(Y\) settings. The optimal gap over their
sampling probabilities is
\begin{equation}
  \nustar
  =
  \begin{cases}
    0,
      & \min_t|\mathcal A_t|\le1,
      \\[1mm]
    1/3,
      & \min_t|\mathcal A_t|\ge2
        \ \text{and}\
        \left|\displaystyle\bigcap_t\mathcal A_t\right|\le1,
      \\[1mm]
    1/2,
      & \left|\displaystyle\bigcap_t\mathcal A_t\right|=2,
      \\[1mm]
    2/3,
      & \mathcal A_t=\{X,Z,Y\}
        \ \text{for every }t.
  \end{cases}
  \label{eq:four-value-gap}
\end{equation}
Equal \(X,Z,Y\) weights attain the optimum in the \(1/3\) and \(2/3\)
cases. In the \(1/2\) case, equal weights on the common setting pair
attain the optimum. The optimal probability assignment is unique in each
of the three nonzero cases.

\begin{proof}
Each orthogonal Bell state violates one of the three setting pairs
\[
  \{X,Y\},
  \qquad
  \{Z,Y\},
  \qquad
  \{X,Z\}.
\]
If \(|\mathcal A_t|\le1\) for some \(t\), one of these pairs is disjoint
from \(\mathcal A_t\). The corresponding orthogonal Bell state is then
not rejected by any available setting at that syndrome pair, and hence
the verification gap is zero.

Now suppose that
\[
  |\mathcal A_t|\ge2
  \qquad
  \text{for every }t.
\]
Equal three-setting weights reject every orthogonal Bell state with
probability at least \(1/3\).

First consider the case in which there is no common setting pair, so that
\[
  \left|\bigcap_t\mathcal A_t\right|\le1.
\]
At least two distinct two-element sets must then occur among the
\(\mathcal A_t\). Up to a permutation of \(X,Z,Y\), take
\[
  \mathcal A_{t_1}=\{X,Y\},
  \qquad
  \mathcal A_{t_2}=\{X,Z\}.
\]
At \(t_1\), the three orthogonal Bell states have rejection
probabilities
\[
  \mu_X+\mu_Y,
  \qquad
  \mu_Y,
  \qquad
  \mu_X,
\]
whereas at \(t_2\) they have rejection probabilities
\[
  \mu_X,
  \qquad
  \mu_Z,
  \qquad
  \mu_X+\mu_Z.
\]
Therefore every strategy satisfies
\[
  \nu
  \le
  \min\{\mu_X,\mu_Y,\mu_Z\}
  \le
  \frac13.
\]
Equal weights attain this value. Equality requires
\[
  \mu_X,\mu_Y,\mu_Z\ge\frac13,
\]
and normalization therefore fixes the unique optimum
\[
  \mu_X=\mu_Y=\mu_Z=\frac13.
\]

Next suppose that
\[
  \left|\bigcap_t\mathcal A_t\right|=2.
\]
Let \(\{P,Q\}\) be the common pair. Equal weights on \(P\) and \(Q\)
reject every orthogonal Bell state with probability at least \(1/2\).
Because the intersection contains only these two settings, at least one
syndrome pair satisfies
\[
  \mathcal A_t=\{P,Q\}.
\]
At that syndrome pair, two orthogonal Bell states are rejected only with
probabilities \(\mu_P\) and \(\mu_Q\), respectively. Hence attaining a
gap of \(1/2\) requires
\[
  \mu_P,\mu_Q\ge\frac12.
\]
Normalization then uniquely gives
\[
  \mu_P=\mu_Q=\frac12,
\]
with zero weight on the third setting.

Finally, suppose
\[
  \mathcal A_t=\{X,Z,Y\}
  \qquad
  \text{for every }t.
\]
The three orthogonal Bell constraints reduce to
\[
  1-\mu_Z,
  \qquad
  1-\mu_X,
  \qquad
  1-\mu_Y.
\]
Their minimum is at most \(2/3\). Equality requires every sampling weight
to be at most \(1/3\), so normalization uniquely gives
\[
  \mu_X=\mu_Z=\mu_Y=\frac13.
\]
This proves Eq.~\eqref{eq:four-value-gap}.
\end{proof}

\section{Steane-code Pauli conventions}
\label{app:symplectic}

This appendix fixes the binary-Pauli, syndrome, and logical-frame
conventions used in the Steane-code analysis.

An \(n\)-qubit phase-free Pauli is represented by
\[
  p=(x\mid z)\in\Ftwo^{2n}.
\]
The commutation bit is
\begin{equation}
  [p,q]
  =
  x_p z_q^{\mathsf T}
  +
  z_p x_q^{\mathsf T}
  \pmod 2.
  \label{eq:symplectic}
\end{equation}
For a stabilizer matrix \(H\), a Pauli batch \(E\) has syndrome
\begin{equation}
  S(E)
  =
  E\Lambda H^{\mathsf T}
  \pmod 2.
\end{equation}

The Steane Hamming support matrix is
\begin{equation}
  H_{\rm Ham}
  =
  \begin{pmatrix}
    0&0&0&1&1&1&1\\
    0&1&1&0&0&1&1\\
    1&0&1&0&1&0&1
  \end{pmatrix}.
\end{equation}
The first three stabilizer rows are \(X\) type and the last three use the
same supports with \(Z\). Since each support has weight four,
\[
  S_{X,a}S_{Z,a}
  =
  Y^{\otimes\operatorname{supp}(a)}
\]
with positive phase, which gives the \(Y\)-syndrome relation in
Eq.~\eqref{eq:visible-records}.

For a correction \(C_s\), the logical commutation bits used throughout
the analysis are
\begin{align}
  r_X(s)
  &=
  [C_s,X_L],
  &
  r_Z(s)
  &=
  [C_s,Z_L],
  \nonumber\\
  r_Y(s)
  &=
  r_X(s)\oplus r_Z(s).
\end{align}
For two code blocks, the aggregate correction bit in each Pauli setting
is the XOR of the corresponding blockwise correction bits.

\section{Decoder optimization and low-noise analysis}
\label{app:ml}

This appendix specifies the decoder conventions and finite searches used
for the constrained optimization, derives the analytic three-parity
scores, and records the low-noise checks reported in the main text.
No probability tolerance is used to identify maximum-likelihood ties.

The numerical calculations are checked against the analytic formulas and
against a separate physical-error evaluation of the residual logical
channel. The accompanying reproducibility package records the numerical
environment, conventions, scripts, correction functions, and
machine-readable results.

\subsection{Correction and probability conventions}
\label{app:probability-conventions}

For each syndrome, \(C_s^{(0)}\) is the minimum-weight Pauli with the
smallest packed integer among tied candidates. Qubit \(i=1,\ldots,7\)
has digit
\[
  d_i=0,1,2,3
\]
for \(I,X,Z,Y\), respectively, and the packed integer is
\[
  \sum_i d_i4^{i-1}.
\]
Syndrome bits follow the row order of Appendix~\ref{app:symplectic};
\((s_1,\ldots,s_6)\) has key
\[
  \sum_i s_i2^{i-1}.
\]
Logical classes \(f=x+2z\) are ordered
\[
  I<X<Z<Y.
\]

Every physical error of syndrome \(s\) belongs to a residual logical
class
\begin{equation}
  f(E)
  =
  \operatorname{frame}\!\left(
    C_{S(E)}^{(0)}E
  \right)
  \in\Ftwo^2.
\end{equation}
For a Pauli distribution \(\pi(E)\), define the joint
syndrome--logical-class probability
\begin{equation}
  M_{s,f}
  =
  \sum_{\substack{E:S(E)=s\\f(E)=f}}
  \pi(E).
  \label{eq:posterior-mass}
\end{equation}
Thus
\[
  M_{s,f}
  =
  \Pr(S=s,F=f).
\]
Whenever \(\Pr(S=s)>0\), maximizing \(M_{s,f}\) at fixed \(s\) is
equivalent to maximizing the posterior
\[
  \Pr(F=f\mid S=s).
\]

The reference maximum-likelihood decoder selects the first class in the
ordering above among exact maxima. In the search over all
maximum-likelihood decoders, every maximizing value of \(f\) is retained.
Multiplying \(C_s^{(0)}\) by the corresponding logical Pauli gives the
allowed correction-bit pair at syndrome \(s\).

If \(d_s\in\Ftwo^2\) is the correction class selected by decoder \(D\)
relative to \(C_s^{(0)}\), the residual distribution in
Eq.~\eqref{eq:residual-logical-channel} is
\begin{equation}
  q_k(D)
  =
  \sum_s M_{s,k\oplus d_s}.
  \label{eq:residual-from-posterior}
\end{equation}
Here \(\oplus\) adds the two-bit logical Pauli labels, and
\[
  F_{\rm dec}(D)
  =
  q_I(D)
  =
  \sum_s M_{s,d_s}.
\]

Every channel in Eq.~\eqref{eq:pauli-simplex-grid}, including the
representative point, has probabilities
\[
  (p_I,p_X,p_Z,p_Y)
  =
  (188,n_X,n_Z,n_Y)/200.
\]
Consequently,
\[
  200^7 M_{s,f}
  \qquad\text{and}\qquad
  200^7 q_k
\]
are integers. We therefore sum integer weights over all physical Pauli
errors and compare integer scores directly. The recovered Bell score has
denominator \(200^{14}\), and its numerator is evaluated with
arbitrary-precision integers. This treatment resolves exact ties and the
small score differences reported in the main text without floating-point
rounding. The accompanying data contain all 64 corrections and residual
distributions for each reported representative decoder.

\subsection{Two-parity constrained search}

Write the syndrome as
\[
  s=(u,v),
  \qquad
  w=u\oplus v.
\]
For a fixed common pair of inferable corrected parities, the three
possible Boolean representations are
\begin{align}
  XZ:\quad
  &r_X=f_X(u),
  &
  r_Z&=f_Z(v),
  \nonumber\\
  XY:\quad
  &r_X=f_X(u),
  &
  r_Y&=f_Y(w),
  \nonumber\\
  ZY:\quad
  &r_Z=f_Z(v),
  &
  r_Y&=f_Y(w).
  \label{eq:pair-functions}
\end{align}
The missing correction bit is fixed by
\[
  r_Y=r_X\oplus r_Z.
\]
Each Boolean function has eight input values and therefore \(2^8\)
truth tables.

To test optimality within the maximum-likelihood family, we examine all
three setting pairs and all
\[
  2^{16}=65{,}536
\]
function pairs against the 64 sets of maximizing logical classes.
At Eq.~\eqref{eq:representative}, the \(XZ\) search fails whereas the
\(XY\) search succeeds. An \(XZ\)-only search would therefore incorrectly
exclude a maximum-likelihood decoder with a positive verification gap.

For reproducibility,
Table~\ref{tab:frame-truth-tables} lists the single-block correction
functions of the three representative decoders compared in the main
text. Each bit string gives the function values on the three-bit inputs
in the order
\[
  000,100,010,110,001,101,011,111,
\]
corresponding to the little-endian keys \(0,\ldots,7\).
A dash means that the visible syndrome does not determine that correction.

\begin{table}[h]
\caption{\label{tab:frame-truth-tables}
Single-block correction functions at
Eq.~\eqref{eq:representative}.
The two-parity and three-parity rows maximize both constrained objectives
in Eqs.~\eqref{eq:codesign} and~\eqref{eq:bell-codesign}.}
\footnotesize
\setlength{\tabcolsep}{4pt}
\begin{ruledtabular}
\begin{tabular}{lccc}
Decoder
&
\(r_X(u)\)
&
\(r_Z(v)\)
&
\(r_Y(u\oplus v)\)
\\
\hline
Reference
&
--
&
--
&
\(01111111\)
\\
Two-parity
&
\(01111111\)
&
--
&
\(01111111\)
\\
Three-parity
&
\(01010101\)
&
\(01010101\)
&
\(01010101\)
\end{tabular}
\end{ruledtabular}
\end{table}

For the unrestricted constrained optimum, the maximizing-class
restriction is removed. Each Boolean-function pair selects one of the
four logical classes at every syndrome. We compute the residual
distribution from Eq.~\eqref{eq:residual-from-posterior} and evaluate the
two objectives in
Eqs.~\eqref{eq:decoder-success}
and~\eqref{eq:recovered-bell-fidelity}.
Exhausting the three possible setting pairs gives the global
\(\nu_0=1/2\) optima by
Theorem~\ref{thm:bell-classification}.

When several candidates tie in one objective, we maximize the other
objective and then retain the first candidate in the order
\[
  XZ,\ XY,\ ZY
\]
and increasing Boolean-function codes. This convention tests whether a
simultaneous optimum exists; it does not assume that every optimum of one
objective optimizes the other.

Each representative decoder is checked directly against all syndrome
pairs and all three orthogonal Bell sectors. Its residual distribution is
also obtained independently by correcting all \(4^7\) physical Pauli
errors rather than by using Eq.~\eqref{eq:residual-from-posterior}.

An explicit zero-gap witness for the reference decoder is the syndrome
pair
\[
  s^{(1)}
  =
  (0,0,0,0,0,0),
  \qquad
  s^{(2)}
  =
  (1,1,0,1,0,0),
\]
with Bell violation label
\[
  (e_X,e_Z)=(1,1).
\]
The \(Y\) parity is unviolated, while the \(X\) and \(Z\) corrections are
unresolved at their respective records. The corresponding state is
orthogonal to the recovered Bell target but passes every available test.

\subsection{Three-parity analytic scores}

The three-parity correction rules are characterized analytically by
Proposition~\ref{thm:affine-frames}. For the Steane code, the resulting
32 affine rules are enumerated in increasing
\[
  (a,c_X,c_Z).
\]
As an independent check, filtering all \(2^{16}\) pairs
\((f_X,f_Z)\) by the three inferability conditions recovers exactly these
32 rules.

Write a physical error as
\[
  E=(x\mid z),
\]
with
\[
  u=H_{\rm Ham}z^{\mathsf T},
  \qquad
  v=H_{\rm Ham}x^{\mathsf T}.
\]
A correction obeying Eq.~\eqref{eq:affine-frames} leaves residual
logical bits
\begin{align}
  x_{\rm res}
  &=
  \mathbf1\cdot x
  \oplus
  r_Z(u,v)
  =
  \bm w_a\cdot x
  \oplus
  c_Z,
  \nonumber\\
  z_{\rm res}
  &=
  \mathbf1\cdot z
  \oplus
  r_X(u,v)
  =
  \bm w_a\cdot z
  \oplus
  c_X,
  \nonumber\\
  \bm w_a
  &=
  \mathbf1
  \oplus
  H_{\rm Ham}^{\mathsf T}a.
  \label{eq:residual-support}
\end{align}
The nonzero words in the row space of \(H_{\rm Ham}\) all have weight
four. Consequently,
\[
  \bm w_0
\]
has weight seven, while every
\[
  \bm w_a,
  \qquad a\ne0,
\]
has weight three. The constants \(c_X,c_Z\) only permute the four
residual Pauli probabilities.

For a support of size \(w\) and zero constants, the three nontrivial
binary Fourier coefficients of the residual distribution are
\[
  \lambda_X^w,
  \qquad
  \lambda_Z^w,
  \qquad
  \lambda_Y^w.
\]
Fourier inversion and Parseval's identity give
\begin{align}
  q_I^{(w)}
  &=
  \frac{
    1+\lambda_X^w+\lambda_Y^w+\lambda_Z^w
  }{4},
  \nonumber\\
  \sum_f
  \bigl(q_f^{(w)}\bigr)^2
  &=
  \frac{
    1+\lambda_X^{2w}
     +\lambda_Y^{2w}
     +\lambda_Z^{2w}
  }{4}.
  \label{eq:parity-scores}
\end{align}

When all channel eigenvalues are nonnegative,
\(q_I^{(w)}\) is a largest component: its difference from each other
component is one half of the sum of two nonnegative Fourier coefficients.
Zero constants therefore maximize the single-block success probability,
while the constants do not affect the recovered Bell fidelity.

Since
\[
  0\le\lambda_P\le1,
\]
weight three performs at least as well as weight seven for both
objectives. This proves Eq.~\eqref{eq:three-parity-scores}. Finally,
\[
  \sum_P(1-\lambda_P)=4p,
\]
so expansion at fixed bias gives Eq.~\eqref{eq:linear-failure}.
This derivation is independent of the finite noise grid used in the
numerical comparison.

\subsection{Low-noise comparison}

For Fig.~\ref{fig:steane-results}(b), we use the independent \(X/Z\)
Hamming decoder introduced before
Eq.~\eqref{eq:two-parity-quadratic}.
We enumerate all
\[
  4^7
\]
physical Pauli errors and let \(N_{f,w}\) denote the number of
weight-\(w\) errors whose residual logical class is \(f\).
Under depolarizing noise,
\[
  q_f(p)
  =
  \sum_{w=0}^{7}
  N_{f,w}
  (p/3)^w
  (1-p)^{7-w}.
\]
The counts obey
\[
  \sum_f N_{f,w}
  =
  \binom{7}{w}3^w,
\]
and
\[
  N_{f,0}=N_{f,1}=0
  \qquad
  \text{for }f\ne I.
\]
There are 147 failing weight-two errors, giving the leading failure
probability
\[
  147(p/3)^2
  =
  \frac{49}{3}p^2.
\]

The plotted markers use 31 fixed rational values of \(p\) between
\(10^{-4}\) and \(0.06\), evaluated with rational arithmetic. The
three-parity formula is independently checked against direct correction
by all 32 affine rules. These computations introduce neither Monte Carlo
uncertainty nor fitted scaling exponents.

\section{Syndrome-record refinement}
\label{app:refinement}

This appendix formalizes the record-refinement problem used in the main
text and gives the corresponding auxiliary-bit counts for the Steane
readout. The decoder is held fixed throughout, so refining the terminal
record does not change the recovery-defined target.

\subsection{Finite refinement problem}

Suppose a measurement setting initially retains a record \(g(s)\), and
\(m\) additional binary syndrome components
\[
  h_a(s),
  \qquad
  a=1,\ldots,m,
\]
are available at assigned costs. We seek a minimum subset
\[
  A\subseteq[m]
\]
such that the required Pauli correction \(r(s)\) becomes a function of
the refined record
\[
  (g,h_A).
\]
The allowed family of auxiliary components is part of the problem
definition. In the Steane calculation, the \(h_a\) are restricted to
specified raw components of the hidden syndrome. Allowing an arbitrary
Boolean statistic such as
\[
  h(s)=r(s)
\]
at unit cost would trivialize the refinement problem.

A \emph{conflicting syndrome pair} is an unordered pair
\((s,s')\) satisfying
\begin{equation}
  g(s)=g(s'),
  \qquad
  r(s)\ne r(s').
  \label{eq:conflict}
\end{equation}
An auxiliary component \(h_a\) distinguishes this pair when
\[
  h_a(s)\ne h_a(s').
\]
A subset \(A\) makes the correction inferable if and only if it
distinguishes every conflicting pair.

Let \(\mathcal U\) denote the set of conflicting pairs and assign a
specified cost
\[
  w_a\ge0
\]
to component \(a\). The minimum-cost refinement is therefore
\begin{align}
  \min_{\bm x\in\{0,1\}^m}\quad&
  \sum_{a=1}^{m}w_ax_a,
  \nonumber\\
  \text{subject to}\quad&
  \sum_{\substack{a:\\h_a(s)\ne h_a(s')}}x_a
  \ge1,
  \qquad
  \forall(s,s')\in\mathcal U.
  \label{eq:hitting-milp}
\end{align}
If a conflicting pair is not distinguished, its two syndromes retain the
same observed record while requiring opposite corrections. Conversely,
if every conflicting pair is distinguished, \(r(s)\) is constant on
every refined record class. This proves the equivalence.

For multi-setting Bell verification, the selected subsets modify the
inferable sets \(\mathcal A_t\) defined in
Appendix~\ref{app:general-records}. The Steane calculation exhausts the
allowed subsets in increasing total size, thereby certifying that no
smaller refinement within the allowed family can provide the required
corrected-parity inferability. We use
\[
  w_a=1
\]
for the raw-component counts reported below; other weights require an
explicit acquisition or communication-cost model.

\subsection{Steane refinement costs and accounting}

For two Steane blocks, the allowed additional raw syndrome components are
basis dependent. In the \(X\) setting we allow
\[
  \{v_a^{(1)},v_a^{(2)}:a=1,2,3\},
\]
while in the \(Z\) setting we allow
\[
  \{u_a^{(1)},u_a^{(2)}:a=1,2,3\}.
\]
In the \(Y\) setting we allow
\[
  \{u_a^{(1)},u_a^{(2)}:a=1,2,3\}
\]
in addition to the visible
\[
  u\oplus v
\]
record.

For the reference decoder, all six \(X\)-setting components form the
unique minimum-cardinality refinement that makes the \(X\) and \(Y\)
corrected parities inferable. Adding all six \(Z\)-setting components
then makes all three corrected parities inferable. Thus six
basis-specific auxiliary syndrome bits are necessary and sufficient for
the two-setting protocol, while twelve are necessary and sufficient for
all three corrected parities.

For the two-parity decoder, the \(X\) and \(Y\) corrected parities are
already inferable from the unrefined records. No auxiliary bits are
therefore required for the two-setting protocol, whereas the six
\(Z\)-setting components form the minimum refinement that makes the
remaining corrected parity inferable.

These counts are basis specific. The same syndrome component used under
two different terminal measurement bases is counted separately. If
\(m_P\) auxiliary bits are supplied in setting \(P\), the total
basis-specific count is
\[
  \sum_P m_P.
\]
For sampling probabilities \(\mu_P\), the average number of additional
bits supplied per test is instead
\[
  \sum_P \mu_P m_P.
\]

For the reference decoder, equal sampling of the \(X\) and \(Y\)
settings with
\[
  (m_X,m_Y)=(6,0)
\]
therefore gives an average of
\[
  \frac12(6)+\frac12(0)=3
\]
additional bits per test.

For equal sampling of all three settings with
\[
  (m_X,m_Z,m_Y)=(6,6,0),
\]
the corresponding average is
\[
  \frac13(6+6+0)=4
\]
additional bits per test.

In both cases, the maximum number of auxiliary bits supplied in any
single test is six.

These numbers quantify only refinement by the allowed raw syndrome
components and should not be interpreted as universal information costs.
If a controller already has access to the full final syndrome and its
associated correction, it may instead provide the required correction bit
directly; the raw-component minima above then do not apply. If that
information is not already available, acquiring it requires additional
physical measurement and has an implementation-dependent cost.

Likewise, syndrome information obtained in an earlier QEC cycle
represents the final syndrome only when no intervening physical errors
change it.

For reproducibility, the accompanying data include an explicit
conflicting syndrome pair for every auxiliary-component subset that is
insufficient to achieve the stated refinement.

\bibliography{refs}

\end{document}